\documentclass[intlimits,twoside,a4paper]{article}
\usepackage[utf8]{inputenc}
\usepackage[eqsecnum]{cmpj3}

\usepackage{booktabs}
\graphicspath{{./}}
\newcommand{\PsiNSO}{\Psi_{\mathrm{NSO}}}

\issue{2026}{29}{4}{43505}
\doinumber{10.5488/CMP.29.43505}

\title[Landscape descriptors for ionic conductors]%
{Energy landscape descriptors as transport proxies for ionic conductors}

\author[A. Vasylenko]{A.~Vasylenko\orcid{0000-0002-6933-0628}\thanks{Email: \email{a.vasylenko@liverpool.ac.uk}.}}
\address{Department of Chemistry, University of Liverpool, L69 7ZD, UK}

\Keywords{ionic transport, ionic solids, nonequilibrium statistical mechanics, percolation}

\date{Received 15 September 2026; revised 31 October 2026; accepted 03 November 2026; published 30 December 2026}
\begin{document}
\maketitle

\begin{abstract}
The nonequilibrium statistical operator (NSO) formalism describes ion transport through a memory kernel inaccessible at structural-database scale. We investigate whether this kernel can be approximated using static energy-landscape statistics while retaining transport information. Reducing the formalism to a single ion in a bond-valence site-energy landscape yields the dimensionless resistance $\Psi_{\mathrm{NSO}}$, combining a Kramers-motivated barrier term for escape over the percolation threshold with Zwanzig-inspired roughness. Computable in seconds, it
 can label structures at database scale, where
transport labels are otherwise unavailable. $\Psi_{\mathrm{NSO}}$ broadly ranks
structural prototypes from open frameworks to close-packed structures as
expected.
Evaluation against
reported room-temperature conductivities for 94 ordered
lithium compounds reveals no detectable association
(Spearman $\rho=-0.16$, $p\approx0.12$; ROC AUC $=0.60$); the sample is too small to exclude a moderate one.
By neglecting collective current correlations and concerted migration, the reduction loses key mechanisms of fast-ion transport. Thus, $\Psi_{\mathrm{NSO}}$ is a theory-motivated screening signal, not a validated conductivity estimator.
\printkeywords

\end{abstract}

\section{Introduction}
\label{sec:intro}

Transport in ionic systems is described in nonequilibrium statistical
mechanics through the nonequilibrium statistical operator (NSO) of
Zubarev~\cite{zubarev}, in which the state of the system is
characterized by a reduced set of observables and the corresponding
quasi-equilibrium operator, with a retarded boundary condition
selecting the irreversible solution of the Liouville equation.
Transport coefficients then follow as time correlation functions of
microscopic currents, with generalized memory kernels describing the
retardation. Since the reduced set need not be restricted to
conserved densities, kinetic and hydrodynamic behaviour can be treated
consistently within one framework -- a programme developed for dense
ionic fluids and melts by Tokarchuk~\cite{tokarchuk1998,markiv2012}.
The same construction has recently been extended to electrolyte ion transport
 in dynamic porous media, where the ion--matrix interaction $\Phi_{\alpha\xi}$ enters the
kinetic equations explicitly~\cite{kostrobij2025}.

Given a material, the formalism yields the macroscopic transport
coefficients from the microscopic dynamics. Identifying compounds
that support fast ionic motion is an inverse problem in computational materials discovery, where
the search over composition and structure has been reshaped by
data-driven methods~\cite{antypov2025, genreview}. Variational
autoencoders~\cite{cdvae}, diffusion models acting directly on the
lattice, fractional coordinates and atom
types~\cite{diffcsp,mattergen,pigen}, and autoregressive language models
over CIF text~\cite{crystallm} now sample plausible structures at scale,
and can be steered by conditioning on formation energy, band gap,
magnetic and mechanical response, local environment diversity or free
text~\cite{mattergen,pigen,chemeleon}.

When targeting properties, a conditioning variable must be available
for every structure in a training set of $10^{5}$--$10^{6}$ entries.
For ionic transport, however, trajectory-based correlation functions
make labelled datasets the principal bottleneck. Nudged elastic band calculations and \emph{ab initio}
molecular dynamics are prohibitively expensive at this scale. Consequently, conductivity-conditioned
generation has advanced furthest where suitable surrogate
or lower-cost labels are available, such as in polymer electrolytes~\cite{polymergen}.

Here we examine one candidate label for crystalline conductors. The bond
valence site energy landscape of the mobile ion is computable in seconds,
and three of its statistics (percolation barrier, roughness of the
accessible region, and dimensionality of the percolating network)
correspond to quantities appearing in the transport formalism above. Bond valence methods are
long established for screening ionic conductors~\cite{adams,sale2012,chen2019,xiao2015,he2020}, and the first and third
of these statistics are the barrier and path dimensionality used as
screening criteria there; local geometry more generally is a productive
source of structural descriptors~\cite{vasylenko2024dd}. Our contribution
is to state which approximations connect the memory kernel to these
static quantities and to evaluate the resulting descriptor against
reported conductivity and known structural families.

\section{Structural descriptor from the memory kernel}
\label{sec:theory}

\subsection{Transport equations in the NSO formalism}
\label{sec:nso}

In the Zubarev nonequilibrium statistical operator method, a set of
parameters of the abbreviated description is selected, the
quasi-equilibrium operator is constructed from the conjugate Lagrange
multipliers, and the Liouville equation is solved subject to a retarded
boundary condition with an infinitesimal source $\varepsilon\to+0$. For
a mobile ionic species of mass $m$, charge $ze$ and number density $n$
in a rigid, charge-compensating framework, the natural set comprises
the Fourier components of the mobile-ion number density
$\hat n_{\mathbf q}$ and the associated current
$\hat{\mathbf j}_{\mathbf q}$. Elimination of the remaining degrees of
freedom yields a generalized transport equation of memory-function
form,
\begin{equation}
\label{eq:memory}
\frac{\partial}{\partial t}\, \langle \hat{\mathbf j}_{\mathbf q}\rangle^t
+ \mathrm{i}\mathbf q\,\frac{k_{\rm B}T}{m\,S(q)}\,\langle \hat n_{\mathbf q}\rangle^t
+ \int_{-\infty}^{t}\! \mathrm{d}t'\;
\mathrm{e}^{\varepsilon (t'-t)}\,
\varphi_{jj}(\mathbf q,\, t-t')\;
\langle \hat{\mathbf j}_{\mathbf q}\rangle^{t'}
= 0,
\end{equation}
where $S(q)$ is the partial static structure factor of the mobile ions
and the memory kernel $\varphi_{jj}(\mathbf q,t)$ is the autocorrelation
function of the projected forces
$(1-\mathcal P)\,\mathrm{i}L\,\hat{\mathbf j}_{\mathbf q}$, evolved with
the orthogonal Liouvillian $(1-\mathcal P)\,\mathrm{i}L$ and normalized
by $\langle|\hat{\mathbf j}_{\mathbf q}|^{2}\rangle_{0}=k_{\rm B}T/m$.
In a crystalline host, the kernel generally couples reciprocal-lattice
components $\mathbf q+\mathbf G$; this coupling to the framework
potential, and the dimensionality of the conduction pathways, is what the
descriptors of section~\ref{sec:descriptors} are designed to approximate.
Combined with the continuity equation, \eqref{eq:memory} gives the
familiar second-order equation for $\langle\hat n_{\mathbf q}\rangle^t$.
In the dc limit, the diffusion coefficient is determined by the zero-frequency memory kernel,
\begin{equation}
\label{eq:friction}
\tau^{-1} \;=\; \lim_{\omega\to 0}\lim_{\mathbf q\to 0}
\operatorname{Re}\tilde\varphi_{jj}(\mathbf q,\omega)
\;=\; \int_{0}^{\infty}\!\mathrm{d}t\;\varphi_{jj}(0,t),
\qquad
D \;=\; \frac{k_{\rm B}T\,\tau}{m},
\end{equation}
The ionic conductivity then
follows from the Nernst--Einstein relation
$\sigma = n z^{2}e^{2} D / (H\,k_{\rm B}T)$, where $H$ is the Haven ratio.

Therefore, all material specificity  enters through the time integral of
the projected-force autocorrelation function $\varphi_{jj}$. The
derivation up to this point is standard within the NSO
formalism~\cite{zubarev,tokarchuk1998} and we do not reproduce it. In
the kinetic equations of reference~\cite{kostrobij2025} the host enters
through an explicit ion--matrix interaction term; its analogue for a
crystalline host is what we now seek to approximate from crystal structure
alone.

\subsection{Reduction to a single ion in a static landscape}
\label{sec:reduction}

We make two approximations to reduce the transport kernel to a single-ion problem.

\bigskip
\noindent\textbf{(A1) Rigid framework.} \quad
The framework is taken as static on the timescale of a single ionic hop,
so that the force on the mobile ion is derived from a time-independent
potential $\Phi(\mathbf r)$. This discards ion--phonon coupling, which is
known to matter: lattice softening has been reported to lower both the
migration barrier and the Arrhenius prefactor~\cite{krauskopf2017},
first-principles work finds no general correlation with the barrier but a
prefactor following the Meyer--Neldel rule~\cite{sagotra2019}, and the
overall balance remains contested~\cite{muy2021}.
A static framework also removes the heat bath, without which the motion
of a single ion in $\Phi(\mathbf r)$ is Hamiltonian and not diffusive.
We therefore reinstate the bath phenomenologically, taking the ion to
perform overdamped Langevin (Smoluchowski) dynamics in
$\Phi(\mathbf r)$ with a single bare diffusivity $D_{0}$; the attempt
frequency then follows from the curvature of $\Phi$ at the site minimum
rather than being an independent parameter. The omitted framework dynamics
 is therefore represented through $D_{0}$.

\bigskip
\noindent\textbf{(A2) Tagged-particle limit.}\quad
Ion--ion correlations are neglected, so $\varphi_{jj}$ reduces to the
autocorrelation of the force $\mathbf F = -\nabla\Phi$ on a single tracer,
\begin{equation}
\label{eq:tagged}
\varphi_{jj}(0,t) \;\longrightarrow\;
\frac{1}{3 m k_{\rm B}T}\,
\big\langle\, \mathbf F^{+}(t)\cdot\mathbf F^{+}(0) \,\big\rangle,
\end{equation}
where $\mathbf F^{+}(t)$ is the random force evolved with the projected
dynamics. The projection is essential: for a bounded potential the time
integral of the ordinary force autocorrelation function
$\langle\mathbf F(t)\cdot\mathbf F(0)\rangle$ vanishes.
The tagged-particle limit sets the Haven ratio to unity and is the
principal limitation of the present treatment. Correlated back-hops and
concerted migration lie outside its scope~\cite{pu2025}, and they matter most in the
materials of greatest interest: molecular dynamics at 900~K gives
correlation factors (as defined in reference~\cite{he2017}) of $3.0$, $3.0$
and $2.1$ for LGPS, LLZO and LATP, corresponding to two or three ions
hopping together on average and to $H \approx 0.3$--$0.5$. The
approximation therefore introduces a substantial systematic error
in absolute conductivity. Since the descriptors are intended to rank
 candidates rather than predict conductivity, the relevant question is whether
  this approximation preserves the ordering of materials; we return to this
  in section~\ref{sec:desc_validation}. Under (A1)--(A2), with the bath
   reinstated as above, the problem reduces
to overdamped diffusion of a single particle in a fixed landscape
$\Phi(\mathbf r)$, for which the effective diffusivity can be obtained in two complementary limits.

\subsection{The static ion--matrix potential and its BVSE estimate}

The bond valence site energy (BVSE) method~\cite{adams}
provides such a potential at negligible computational cost.
 A closely related bond-valence energy landscape
construction~\cite{sale2012}
differs mainly in pathfinding and in the treatment
of Coulomb repulsion; we use the softBV parameterization~\cite{chen2019}.
 A probe ion of the mobile species is
placed on a grid throughout the unit cell and assigned a Morse-type
energy from its bond valences to the framework anions,
\begin{equation}
\label{eq:bvse}
E_{\mathrm{BVSE}}(\mathbf r)
= D_{\mathrm M} \sum_{\xi}
\Big\{ \Big[\tfrac{s_{\xi}(\mathbf r)}{s_{\min}}\Big]^{2}
- 2\,\tfrac{s_{\xi}(\mathbf r)}{s_{\min}} \Big\}
+ E_{\mathrm{rep}}(\mathbf r),
\qquad
s_{\xi} = \exp\!\left[\frac{R_{0}-R_{\xi}(\mathbf r)}{b}\right],
\end{equation}
summed over framework anions $\xi$ within a cutoff $r_{c}$ at distances
$R_{\xi}(\mathbf r)$. Here, $R_{0}$ and $b$ are bond-valence
parameters~\cite{adams}, the Morse decay constant being identified with
$b$ in the softBV parameterization~\cite{chen2019}; $s_{\min}$ is the bond
valence at the equilibrium distance $R_{\min}$ (not a minimum over
$\mathbf r$); $D_{\mathrm M}$ is the Morse well depth (not the
diffusivity $D_{0}$ of section~\ref{sec:reduction}); and
$E_{\mathrm{rep}}$ is the screened Coulomb repulsion from framework
cations.

\bigskip
\noindent\textbf{(I1) Identification of the ion--matrix potential.}\quad
We identify $\Phi(\mathbf r)$ with $E_{\mathrm{BVSE}}(\mathbf r)$. This is an
additional modelling assumption: BVSE constructs the energy of a single probe ion
 in a rigid framework, consistent with (A1)--(A2), but does not account for interactions
 within the mobile-ion sublattice. Compared with nudged elastic band calculations,
 BVSE barriers agree reasonably at a low mobile-ion concentration
 but can be systematically underestimated at higher concentrations~\cite{chen2019}.
 We therefore use $E_{\mathrm{BVSE}}$ only as an estimate of the spatial organization of $\Phi$,
 specifically its basin topology and connectivity. The resulting statistics are consequently treated
  as structural proxies for transport.

\subsection{Landscape statistics and the friction kernel}
\label{sec:roughness}

Two limiting results connect landscape geometry to the effective
diffusivity, and hence through equation~\eqref{eq:friction} to the friction
kernel.

\bigskip
\noindent\textbf{Barrier-dominated limit.}\quad
Where transport proceeds by activated hopping between well-separated
basins, Kramers' theory gives an escape rate
$k \propto \exp(-\beta \Delta E^{\ddagger})$,
$\beta = 1/k_{\rm B}T$~\cite{hanggi}. On a network of basins connected by
barriers of different heights, the macroscopic activation energy is set
by the critical path~\cite{ahl1971}: the lowest energy ceiling at which a
connected path of the required dimensionality spans the crystal, i.e., the percolation threshold of the
sublevel sets of $E_{\mathrm{BVSE}}$.

\bigskip
\noindent\textbf{Roughness-dominated limit.}\quad
Where the landscape carries fine structure superimposed on a smoother
background, decompose
$\Phi(\mathbf r) = \Phi_{0}(\mathbf r) + \Phi_{r}(\mathbf r)$ with
$\langle \Phi_{r}\rangle = 0$ and $\mathrm{Var}[\Phi_{r}] = \varepsilon^{2}$,
where $\Phi_{r}$ varies on a length scale short compared with that of
$\Phi_{0}$. For diffusion in one dimension Zwanzig~\cite{zwanzig1988}
showed that the effective diffusivity is then renormalized by a factor
depending only on the equilibrium statistics of the roughness,
\begin{equation}
\label{eq:zwanzig}
D^{*} \;=\; \frac{D_{0}}{\big\langle \re^{\beta\Phi_{r}}\big\rangle
 \big\langle \re^{-\beta\Phi_{r}}\big\rangle}
\;\xrightarrow[\text{Gaussian } \Phi_{r}]{}\;
D_{0}\,\exp\!\big[-(\beta\varepsilon)^{2}\big].
\end{equation}
For $d>1$, the one-dimensional expression provides a lower bound, while weak
Gaussian roughness gives
$D^{*}\simeq D_{0}\exp[-(\beta\varepsilon)^{2}/d]$~\cite{dean2007}.
For $\beta\varepsilon\gtrsim1$, the exponential suppression arises
from transient trapping in roughness minima, which prolongs the random-force correlations;
it is therefore encoded in the time integral of the kernel in equation~\eqref{eq:friction}.
We use $\varepsilon$ as a measure of the fine-scale energetic
roughness of the accessible landscape.

\bigskip
\noindent\textbf{Combined form.}\quad
Combining the two limiting contributions as a multiplicative approximation gives
 the effective diffusivity $D_{\mathrm{eff}}$, in which the
one-dimensional renormalization $D^{*}/D_{0}=\exp[-(\beta\varepsilon)^{2}]$ of
equation~\eqref{eq:zwanzig}, the strongest suppression compatible with a given
$\varepsilon$, multiplies the Kramers factor
$\exp(-\beta\Delta E_{\mathrm{perc}})$ for escape over the percolation
threshold, with the bare diffusivity $D_{0}$ of section~\ref{sec:reduction}
absorbed into the hopping prefactor $\nu a^{2}$,
\begin{equation}
\label{eq:combined}
D_{\mathrm{eff}} \;\sim\;
\frac{d_{\mathrm{perc}}}{3}\, \nu a^{2}\,
\exp\!\big[-\beta \Delta E_{\mathrm{perc}}
           - (\beta\varepsilon)^{2}\big],
\end{equation}
where $\nu$ is an attempt frequency, $a$ is a hop distance, and
$d_{\mathrm{perc}}$ is the number of independent lattice directions along
which the sublevel set percolates, entering as the number of channels
contributing to the trace of the conductivity tensor. $D^{*}$
of equation~\eqref{eq:zwanzig} carries the roughness contribution alone, whereas
$D_{\mathrm{eff}}$ carries the barrier and the channel count as well. The
composite descriptor of equation~\eqref{eq:psi} and the slope argument of
section~\ref{sec:desc_validation} both refer to $D_{\mathrm{eff}}$.

\subsection{Descriptors}
\label{sec:descriptors}

Equation~\eqref{eq:combined} identifies three structural quantities, each
computed directly from the BVSE grid.

\bigskip
\noindent\textbf{$X_1$ --- landscape roughness.} \quad
The standard deviation of $E_{\mathrm{BVSE}}$ restricted to the accessible
region
$\mathcal A = \{\mathbf r : E_{\mathrm{BVSE}}(\mathbf r) \leqslant E_{\min} + \Delta\}$,
with $\Delta = 1.5$~eV,
\begin{equation}
\label{eq:x1}
X_1 \;=\;
\mathrm{std}\big[\,E_{\mathrm{BVSE}}(\mathbf r)\,\big]_{\mathbf r \in \mathcal A}.
\end{equation}
Restricting to $\mathcal A$ excludes the framework cores, which dominate
the variance of the full grid but are not accessible to the mobile ion.
The fixed cutoff also means that $X_1$ depends on the choice of $\Delta$.
For structures with
$\Delta E_{\mathrm{perc}}>\Delta$, $\mathcal A$ does
not itself percolate, so $X_1$ is then a statistic over disconnected
basins. The value $\Delta=1.5$~eV is fixed throughout (section~\ref{sec:desc_comp}).

\bigskip
\noindent\textbf{$X_2$ --- percolation barrier.} \quad
\texttt{bvlain}~\cite{bvlain} reports the lowest ceiling at which the sublevel set of
$E_{\mathrm{BVSE}}$ percolates separately for each dimensionality,
$E_{1D} \leqslant E_{2D} \leqslant E_{3D}$, measured from the global minimum. $X_2$
is the ceiling for the \emph{highest} dimensionality that percolates:
$X_2 = \Delta E_{\mathrm{perc}} = E_{d^{*}} - E_{\min}$, with
$d^{*}=3$ if $E_{3D}$ is finite, else $2$, else $1$. This is the quantity
entering the Kramers factor in equation~\eqref{eq:combined}. Thus, $X_2$
corresponds to the Arrhenius activation energy in the barrier-dominated
regime for the pathway of dimensionality $d^{*}$, rather than to the
lowest energy at which any percolation first appears.

\bigskip
\noindent\textbf{$X_3$ --- percolation dimensionality.}\quad
The dimensionality $d^{*}\in\{1,2,3\}$ selected above, corresponding to the
highest number of independent lattice directions along which percolation is
achieved at any finite ceiling. It enters equation~\eqref{eq:combined} as a
channel count. $X_2$ and $X_3$ are therefore coupled by construction,
both being defined with respect to the same $d^{*}$.

 \bigskip
 \noindent\textbf{(I2) Identification of the roughness parameter.}\quad
We take $X_1$ as the estimator of the Zwanzig amplitude $\varepsilon$.
This is weaker than (I1): Zwanzig's $\varepsilon$ refers to a homogeneous
random component on a smooth background, whereas $X_1$ is computed over a
periodic landscape without that decomposition and therefore also captures
variation associated with the large-scale landscape, i.e., part of which
enters $X_2$. $X_1$ and $X_2$ are consequently expected to be correlated, as
confirmed empirically in section~\ref{sec:desc_validation}.

\bigskip
\noindent\textbf{Composite.} \quad
Equation~\eqref{eq:combined} implies that the natural scalar is the
exponent itself,
\begin{equation}
\label{eq:psi}
\PsiNSO \;=\;
\beta\,\Delta E_{\mathrm{perc}}
\;+\; \beta^{2}\varepsilon^{2}
\;-\; \ln d_{\mathrm{perc}},
\qquad
D_{\mathrm{eff}} \sim \frac{\nu a^{2}}{3}\, \re^{-\PsiNSO},
\end{equation}
a dimensionless transport resistance, additive in its barrier and
roughness contributions, with lower values more favourable. Values quoted
below use $T=300$~K, for which $\beta\simeq38.7$~eV$^{-1}$. A $0.3$~eV
barrier contributes $\simeq11.6$, whereas a $0.2$~eV roughness contributes
$\simeq60$, so the roughness term can dominate numerically. Since the two
terms have different temperature dependences, their relative importance
varies with temperature (section~\ref{sec:desc_validation}).

\section{Methods}
\label{sec:methods}

\subsection{Descriptor computation}
\label{sec:desc_comp}

BVSE landscapes were evaluated with \texttt{bvlain}~\cite{bvlain} at
grid resolution $0.2$~\AA, $r_{\mathrm{cut}} = 10$~\AA, $k = 100$, and
percolation ceiling $E_{\mathrm{cut}} = 5.0$~eV.
The accessible region $\mathcal A$ defining $\varepsilon$ was the sublevel
set at $E_{\min} + \Delta$ with $\Delta = 1.5$~eV. This fixed cutoff was chosen
  before any
validation in order to provide a permissive definition of the accessible
landscape; it is higher than the $1.2$~eV cutoff used for one-dimensional
paths in high-throughput screening~\cite{he2020}, and so
retains structures whose percolation threshold lies above that value.

One mobile species was assigned per structure according to the priority order
Li $>$ Na $>$ K $>$ Mg $>$ Ca $>$ Zn $>$ Ag $>$ Cu. Oxidation
states were assigned using a fallback sequence of bond-valence analysis,
composition-based inference, and fixed-valence lookup; structures for which
 all three failed were discarded. Partial occupancies were resolved to ordered models before
scoring. Structures for which no finite percolation barrier was found in any dimension
were recorded as failures and excluded from descriptor-based analyses.

\subsection{Structure pool}
\label{sec:pool}

The full ICSD~\cite{icsd} extraction (200~809 entries) was reduced to
an ordered, non-redundant population. Entries whose reported
composition disagreed with their CIF-derived reduced composition were
dropped, the remainder deduplicated on (reduced composition, structure
type) so that different reported cell multiples of the same substance
count once, and disordered or unlabelled entries were removed. This
leaves 38~170 ordered ICSD structures with a unique (composition,
structure type) pair, spanning 6~522 distinct structure types. Since 
only a crystallographically resolved cation position is meaningful for
BVSE mobile-ion scoring, the pool was further restricted to structures
containing at least one candidate mobile cation (Li, Na, K, Mg, Ca, Zn, Ag
or Cu. H was excluded since in ICSD, it occurs both as a hydride anion and as a potential mobile cation,
and this distinction cannot be made reliably at this stage, leaving 11~598
structures. Two technologically prominent fast-ion-conductor families,
LGPS and argyrodite, have no ordered representative in ICSD: the
entries at these compositions are reported as crystallographically
disordered (Ge/P and S/Cl site-mixing, respectively). One ordered ground-state structure for each was therefore
pulled from the Materials Project \cite{mp} instead, giving $11~600$ structures in
total.

BVSE scoring (section~\ref{sec:desc_comp}) was run on the full
$11~600$-structure pool above, with no further atom-count limit; this
is the only reference population used in section~\ref{sec:psi_dist} below.
Of the $11~600$, $6~636$ resolve oxidation states and complete BVSE scoring;
 the remainder fail at this stage, including intermetallic and largely covalent
 compounds for which the bond-valence parameterization is not applicable. Of these
$6~636$, $5~802$ find a percolating pathway in at least one dimension
below $E_{\mathrm{cut}}$ and $834$ do not.

The resulting set comprises ionic compounds containing a plausible mobile
 cation and is biased towards chemistries for which bond-valence parameters
  are well established. Since no size limit is imposed, the five benchmark
  conductors discussed in section~\ref{sec:psi_dist} are members of this pool: NASICON,
$\beta$-alumina and LLZO as native ICSD entries at their true cell size,
LGPS and argyrodite as the two Materials Project additions above.
To respect the ICSD licence, the
released table contains collection codes, formulae and derived
quantities only; no structural data are redistributed.

\subsection{External validation dataset}
\label{sec:extval}

Room-temperature ($15$--$35^{\circ}$C) lithium conductivities were taken
from the Liverpool Li-ion conductivity database~\cite{lidb} ($820$
entries, $214$ sources,
$480$ unique compositions, with an
expert-assigned structural family label). Each database composition was
resolved to a Materials Project structure by exact reduced-formula match
where available (tie-broken by lowest DFT energy above hull). Failing
that, by the nearest composition within the same chemical system, defined
as the entry whose per-element atomic fractions differ from the database
 composition by at most $5\%$ for every element; ties were broken by
 lowest energy above hull. No atom-count limit is applied: structures are resolved
  directly against Materials Project and do not draw on the
   ICSD-derived pool of section~\ref{sec:pool}. Structures were then scored by the descriptor
procedure of section~\ref{sec:desc_comp}, with the mobile species fixed to
Li$^{+}$ since the database is Li-only. This yields $n=94$ structures
with both a finite $\Psi_{\mathrm{NSO}}$ and a reported conductivity, after
excluding glass/amorphous entries (inapplicable to a periodic BVSE
landscape by construction) and compositions with no appropriate structural
match.

 Three properties of the resulting set bear on the validation below.
Repeated measurements of one composition are aggregated by the median of
$\log_{10}\sigma$. The $94$ points are not independent: they occupy $59$
distinct Materials Project structures, so the effective sample size is smaller
than $94$ and the power figure quoted in section~\ref{sec:desc_validation}
correspondingly optimistic. And the exclusions are not random with respect to
conductivity, the surviving set being depleted in fast conductors relative to
the database. Appendix~\ref{app:reduction} gives the step-by-step reduction
and the counts behind each property.

\section{Results and discussion}
\label{sec:results}

\subsection{Descriptor plausibility}
\label{sec:desc_validation}

We test the descriptor in two ways: quantitatively against reported
conductivity, and qualitatively through the ordering of known structural
families (section~\ref{sec:psi_dist}).

\begin{figure}[t]
\centering
\includegraphics[width=0.95\textwidth]{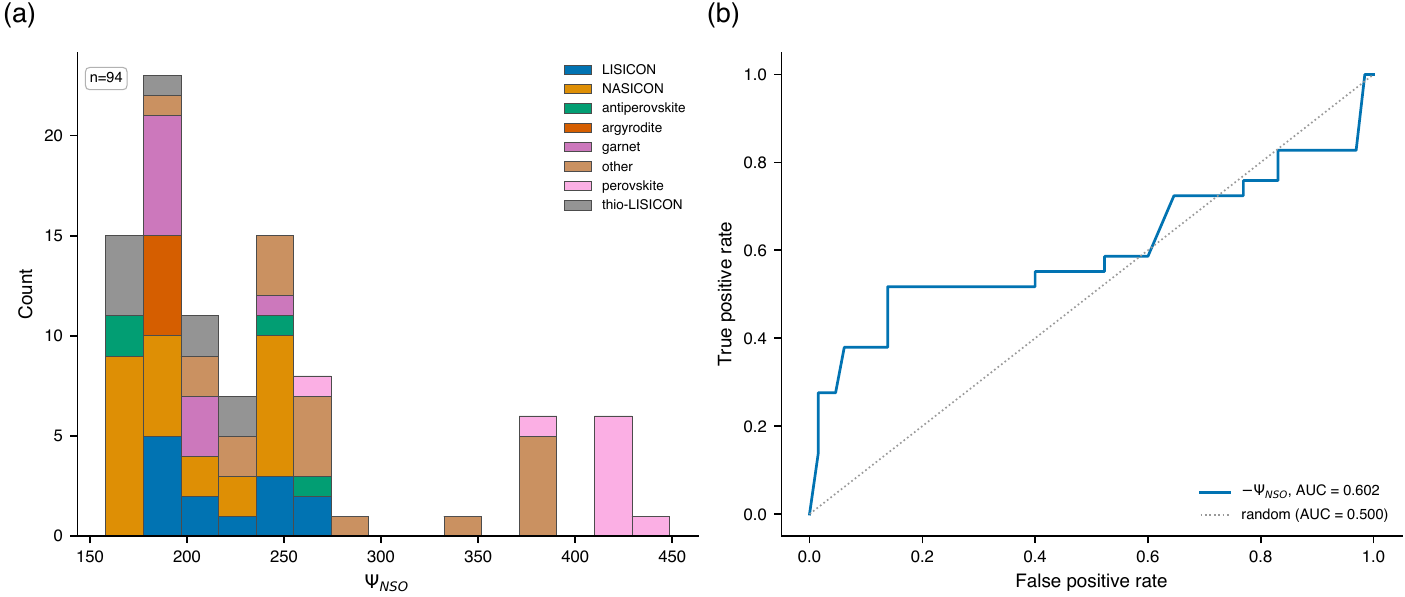}
\caption{(Colour online) External validation against
 reported conductivity, $n=94$
lithium compounds resolved to Materials Project structures
(section~\ref{sec:extval}), coloured by expert-assigned structural family.
(a) $\PsiNSO$ against reported
$\log_{10}\sigma$: Spearman $\rho=-0.163$ ($p=0.12$), not significant.
(b) The same data as a binary ``fast conductor'' classifier
($\log_{10}\sigma\geqslant-4$): $\PsiNSO$ reaches ROC AUC $=0.602$ against a
chance value of $0.500$, not significantly above chance.}
\label{fig:validation_null}
\end{figure}

\bigskip
\noindent\textbf{Test against reported conductivity.}\quad
On the $n=94$ structures of section~\ref{sec:extval}, $\PsiNSO$ shows no detectable association with reported
conductivity (figure~\ref{fig:validation_null}). Spearman rank
correlation between $\PsiNSO$ and $\log_{10}\sigma$ is not significant
($\rho=-0.163$, $p\approx0.12$). With $n=94$ the smallest
correlation detectable at $80\%$ power, after Holm correction across the four
tests of table~\ref{tab:components}, is $|\rho|\simeq0.35$, so the test does
not distinguish the absence of a relationship from a moderate one. Measurement
noise is not the binding constraint: the intraclass correlation of
$\log_{10}\sigma$ across compositions measured by more than one source, i.e.,
the fraction of variance lying between compositions rather than between
sources, is ICC $=0.69$, which bounds the attainable correlation at
$\sqrt{\mathrm{ICC}}\simeq0.83$. The literal prediction of
equation~\eqref{eq:psi}, a slope
$\mathrm d\log_{10}\sigma/\mathrm d\PsiNSO=-1/\ln 10=-0.434$ at fixed
carrier density and prefactor, is not recovered (fitted slope
$-0.002\pm0.007$, $95\%$ CI). This comparison carries little weight:
carrier density and $\nu a^{2}$ vary between compounds, and at the
predicted slope the interquartile range of $\PsiNSO$ in the reference
pool ($241$--$367$) would span about $55$ decades of conductivity, so the
absolute scale of $\PsiNSO$ cannot be interpreted quantitatively
(section~\ref{sec:descriptors}). As a binary classifier of ``fast''
conductors ($\log_{10}\sigma \geqslant -4$ with $\sigma$ in S\,cm$^{-1}$, $29$
of $94$ structures), $\PsiNSO$ reaches ROC AUC $=0.602$, about $1.6$
standard errors above the chance value of $0.5$ ($p\approx0.12$).
  The
 AUC of a single score is a rescaled Mann--Whitney statistic,
  so it is not
independent evidence.

\begin{table}[h]
	\centering
	\caption{Component-wise external validation against reported conductivity,
		$n=94$ (section~\ref{sec:extval}); pre-specified rows, reported regardless of
		outcome. $X_3$ (dimensionality) is omitted: every structure on this set
		percolates in three dimensions, so it has zero variance here. It varies over
		the full pool but enters $\PsiNSO$ with negligible weight there too
		(section~\ref{sec:psi_dist}).}
	\label{tab:components}
	\begin{tabular}{lcccccc}
		\toprule
		Descriptor & $n$ & $\rho$ & 95\% CI & $p_{\mathrm{Holm}}$ & AUC & $p_{\mathrm{AUC}}$ \\
		\midrule
		$\PsiNSO$ (as computed) & 94 & $-0.163$ & $[-0.379,\ 0.070]$ & $0.462$ & $0.602$ & $0.116$ \\
		$X_2$ (barrier)         & 94 & $-0.103$ & $[-0.320,\ 0.124]$ & $0.705$ & $0.567$ & $0.304$ \\
		$X_1$ (roughness)       & 94 & $-0.027$ & $[-0.255,\ 0.196]$ & $0.795$ & $0.536$ & $0.583$ \\
		$\PsiNSO$, exact Zwanzig average & 94 & $-0.124$ & $[-0.335,\ 0.105]$ & $0.705$ & $0.573$ & $0.262$ \\
		\bottomrule
		\multicolumn{7}{@{}p{13.5cm}@{}}{\footnotesize On this set, $\PsiNSO$ is dominated by roughness rather than barrier
			(Spearman $\rho(\PsiNSO,X_1)=+0.938$, $\rho(\PsiNSO,X_2)=+0.265$), unlike
			over the full pool ($n=5~802$: $\rho(\PsiNSO,X_1)=+0.789$,
			$\rho(\PsiNSO,X_2)=+0.836$, comparably weighted).
			The $80\%$-power detection limit for these tests and the
			measurement-noise ceiling on any structure-only descriptor against this
			database are given in section~\ref{sec:desc_validation}; no row above
			reaches the detection limit.} \\
	\end{tabular}
\end{table}

Screening studies with this landscape validate the percolation
barrier against activation energies from individual Arrhenius fits, and against nudged-elastic-band migration barriers~\cite{adams,chen2019}, whereas the target here is room-temperature $\sigma$
pooled across $214$ sources, which additionally reflects the prefactor,
carrier concentration and microstructure.
Several factors may contribute: $n=94$ is small once split by
family; database compositions are frequently doped or off-stoichiometric
and are approximated by the nearest Materials Project parent
structure;
measurements are pooled across $214$ sources with uncontrolled variation in
method and sample quality; approximation (A2) of section~\ref{sec:reduction}
discards concerted migration known to contribute to transport in several fast
conductors~\cite{he2017,pu2025}; and the
roughness term may be strongly influenced by the width of the
accessible-energy window (section~\ref{sec:descriptors}).
 Of these, the approximation of doped compositions by
ordered parents acts selectively and removes the faster entries, whereas the
glass and amorphous exclusion removes slower ones (section~\ref{sec:extval}). The
direction of the net bias is known, but its effect on $\rho$ cannot be
estimated from the surviving data.
 We do not attempt to apportion the shortfall among these.

Breaking $\PsiNSO$ into its components on this set gives
Spearman $\rho=-0.103$ (barrier), $-0.027$ (roughness), and $-0.124$
($\PsiNSO$ recomputed with the exact Zwanzig average in place of the
Gaussian closure), against $-0.163$ for $\PsiNSO$ as used throughout;
none reach significance after Holm correction across the four tests
(table~\ref{tab:components}).
The $0.35$ detection limit quoted
above applies to the four Holm-corrected tests of table~\ref{tab:components};
for a single uncorrected test it is $0.29$, still well above the observed
$|\rho|=0.163$. Detecting an effect that size at $80\%$ power in a single test
would require $n\simeq310$ matched structure--conductivity pairs, more than the
curated room-temperature data support (table~\ref{tab:attrition}), and the
dependence between points noted in section~\ref{sec:extval} makes that an
underestimate.

$X_1$ and $X_2$ are correlated over the pool as anticipated by
(I2): $\rho=0.361$ for $n=5~802$ (section~\ref{sec:psi_dist}). On the validation set, the corresponding
correlation is only $\rho=0.030$, $n=94$, below the $80\%$-power detection limit.

\bigskip
\noindent\textbf{Temperature dependence.}\quad
The two terms of $\PsiNSO$ scale differently with
$\beta=1/k_BT$, linearly for the barrier and quadratically for the
roughness, so $\PsiNSO$ can be evaluated at different temperatures from
the same landscape. The crossover at which the two terms are equal occurs
at $\beta^{*}=\Delta E_{\mathrm{perc}}/\varepsilon^{2}$; for the
illustrative values used above ($\Delta E_{\mathrm{perc}}=0.3$~eV,
$\varepsilon=0.2$~eV), this gives $\beta^{*}\simeq7.5$~eV$^{-1}$, or
$T^{*}\simeq1550$~K, well above typical operating temperatures of solid
electrolytes. Over the relevant temperature range, roughness therefore
remains the larger contribution, although increasing temperature shifts
the relative weight towards the barrier. This follows from the functional
form alone and is not tested here.

\subsection{Descriptor distribution over known structures}
\label{sec:psi_dist}

\begin{figure}[h]
	\centering
	\includegraphics[width=\textwidth]{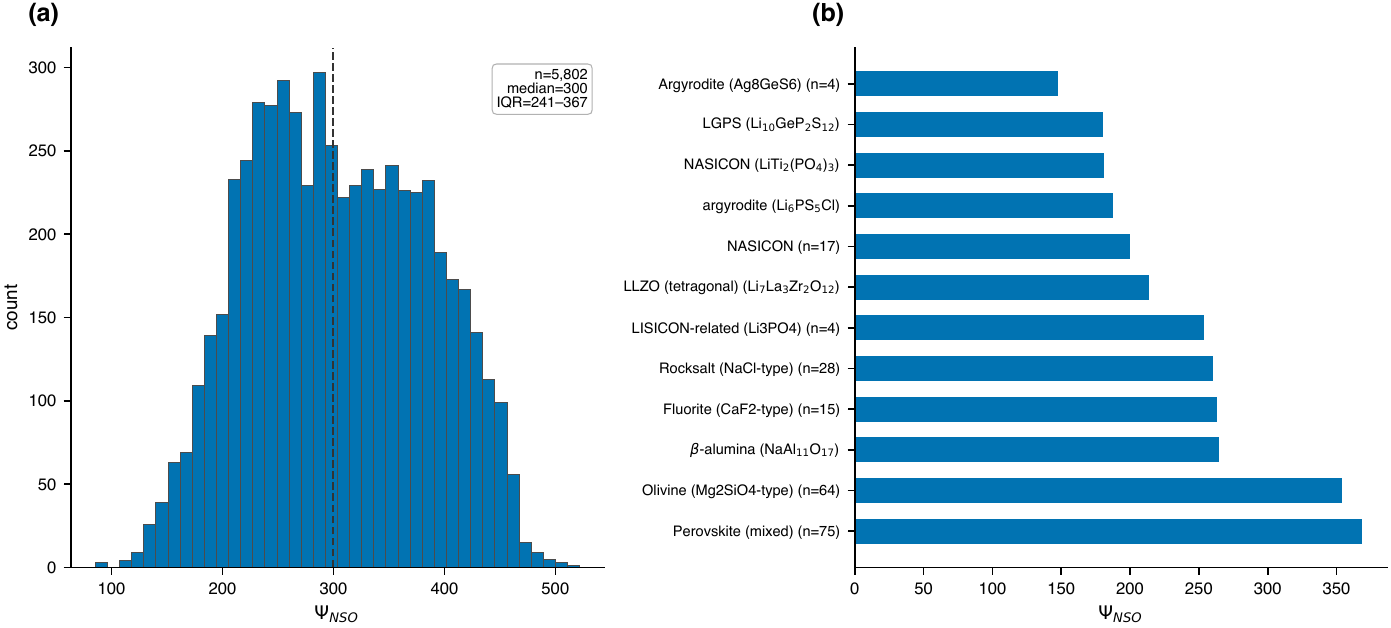}
	\caption{(Colour online) (a) Distribution of $\PsiNSO$ over every pool structure with a
		finite value ($n=5~802$ of $11~600$; median $300$, interquartile
		range $241$--$367$). (b) Median $\PsiNSO$ for the seven
		structural-prototype families with at least one validly scored member
		($n=4$--$75$ each), together with the five named benchmark conductors,
		shown on the same $\PsiNSO$ axis. Named-compound values, mobile ion and
		component breakdown are given in table~\ref{tab:benchmarks}.}
	\label{fig:psi_dist}
\end{figure}

Of the $11~600$ pool structures, $5~802$ ($50\%$) return a finite
$\PsiNSO$, with median $300$ and interquartile range $241$--$367$
(figure~\ref{fig:psi_dist}a). Of these, $4~542$ ($78.3\%$) percolate in three
dimensions, $774$ ($13.3\%$) in two and $486$ ($8.4\%$) in one.
 $d_{\mathrm{perc}}$ therefore varies across the pool, but enters $\PsiNSO$
only through $-\ln d_{\mathrm{perc}}$, whose entire range is $0$ to
$\ln 3 = 1.099$ against a median $\PsiNSO$ of $300$ and an interquartile range
of $127$. Deleting the term leaves the ranking untouched (Spearman
$\rho=0.99999$ between $\PsiNSO$ and $\PsiNSO + \ln d_{\mathrm{perc}}$), so
$\PsiNSO$ is effectively untested with respect to pathway dimensionality.

At the pool median, $\varepsilon\approx0.39$~eV and
$\Delta E_{\mathrm{perc}}\approx1.84$~eV, giving roughness and barrier
contributions of approximately $230$ and $71$, respectively. The
corresponding apparent activation energy,
$E_a=\Delta E_{\mathrm{perc}}+2\beta\varepsilon^2$, is approximately
$13.6$~eV, far above measured values for Li conductors. The Gaussian
closure therefore substantially overestimates the roughness contribution
at the scale of the present pool; the exact Zwanzig average should instead
be evaluated directly from the landscape rather than inferred from
$X_1$ alone.

The most favourable family is the Ag$_8$GeS$_6$-type argyrodites
($n=4$, median $148$), followed by NASICON ($n=17$, median $200$).
LISICON-related $\gamma$-Li$_3$PO$_4$ ($n=4$, $254$), rocksalt
($n=28$, $261$) and fluorite ($n=15$, $263$) cluster in the middle,
while olivine ($n=64$, $354$) and perovskite ($n=75$, $369$) are least
favourable. Within olivine, $18$ of $64$ structures have
$d_{\mathrm{perc}}=2$ and $3$ have $d_{\mathrm{perc}}=1$; these
lower-dimensional members occupy the unfavourable tail of the family
distribution.

The five named benchmark conductors also lie towards the favourable end
of the distribution (figure~\ref{fig:psi_dist}b). LGPS~\cite{kamaya2011}
($180$) and NASICON
(LiTi$_2$(PO$_4$)$_3$~\cite{aono1990}, $181$) are followed by argyrodite
(Li$_6$PS$_5$Cl~\cite{deiseroth2008}, $188$), tetragonal LLZO ($214$) and $\beta$-alumina
($264$). The NASICON benchmark is itself one of the $17$ structures
contributing to the NASICON family median and is therefore not an
independent comparison. The LLZO value corresponds to the ordered
tetragonal Materials Project structure available in the pool rather than
the cubic phase commonly associated with fast LLZO, which in practice is
stabilized by aliovalent substitution~\cite{geiger2011}. The $\beta$-alumina
structure gives $d_{\mathrm{perc}}=2$, consistent with its established
two-dimensional conduction planes~\cite{peters1971}, the only check here
that $d_{\mathrm{perc}}$ is assigned correctly.

This ordering should not be interpreted as a separation of fast and slow
conductors. Several families contain undoped parent structures whereas
their technologically relevant fast conductors are aliovalently doped,
including LISICON derivatives, stabilized zirconia, doped ceria and
cubic LLZO. The clearest case is perovskite, whose fast lithium conductor
Li$_{3x}$La$_{2/3-x}$TiO$_{3}$~\cite{stramare2003}
is a
vacancy-bearing solid solution: ten of the nineteen perovskite compositions
reaching the scoring stage returned no percolating path below
$E_{\mathrm{cut}}$, and they are the whole of the loss at that step
(section~\ref{sec:extval}; table~\ref{tab:attrition}). The fluorite group also contains predominantly antifluorite
$M_2X$ compounds rather than conventional $MX_2$ fluorites. More
generally, the mobile species varies within most families because it is
assigned per structure; rocksalt and perovskite, for example, contain
eight different candidate mobile cations. The family medians therefore
test broad structural distinctions rather than controlled comparisons of
transport within a single chemistry.

\begin{table}[h]
\centering
\caption{The five named benchmark conductors of figure~\ref{fig:psi_dist},
scored with the same pipeline and settings as section~\ref{sec:desc_comp};
members of the pool of section~\ref{sec:pool}, not separate additions.
Pool median for comparison: $\PsiNSO=300$.}
\label{tab:benchmarks}
\begin{tabular}{lccccc}
\toprule
Material & mobile ion & $X_2$ (eV) & $X_1$ (eV) & $d_{\mathrm{perc}}$ & $\PsiNSO$ \\
\midrule
Li$_{10}$GeP$_2$S$_{12}$ (LGPS) & Li$^+$ & $0.615$ & $0.324$ & 3 & $180$ \\
LiTi$_2$(PO$_4$)$_3$ (NASICON) & Li$^+$ & $0.664$ & $0.324$ & 3 & $181$ \\
NaAl$_{11}$O$_{17}$ ($\beta$-alumina) & Na$^+$ & $0.146$ & $0.416$ & 2 & $264$ \\
Li$_7$La$_3$Zr$_2$O$_{12}$ (LLZO, tetragonal) & Li$^+$ & $0.547$ & $0.360$ & 3 & $214$ \\
Li$_6$PS$_5$Cl (argyrodite) & Li$^+$ & $0.293$ & $0.344$ & 3 & $188$ \\
\bottomrule
\end{tabular}
\end{table}

\section{Conclusions}
\label{sec:conclusions}

We have set out an identification connecting the memory-kernel
description of ionic transport to three statistics of the bond valence
site energy landscape: roughness through Zwanzig's result for diffusion in
a rough potential, and barrier and pathway dimensionality through Kramers
escape and percolation. The reduction from the transport equations to
these statistics rests on two approximations and two identifications,
set out in section~\ref{sec:theory}, and yields the dimensionless transport
resistance $\PsiNSO$ of equation~\eqref{eq:psi}.

Against reported conductivity for $94$ lithium compounds resolved to
Materials Project structures, $\PsiNSO$ does not detect an association
with conductivity (Spearman $\rho=-0.163$, $p\approx0.12$; $\text{ROC AUC}
=0.602$; section~\ref{sec:desc_validation}). At this sample size the
smallest detectable $|\rho|$ is $0.35$, so the evaluation cannot distinguish the
absence of a relationship from a moderate one; a conclusive single test at the
observed effect size would need $n\simeq310$ matched pairs. Several
factors may contribute,
including the small sample, approximation of doped compositions by parent
structures, measurements pooled across $214$ sources, neglect of
concerted migration in the tagged-particle reduction~\cite{he2017,pu2025}, and the strong
dependence of the roughness term on the accessible-energy window.
 The approximation by ordered parents and the exclusion of glass and
amorphous entries act systematically rather than randomly, leaving the
surviving set depleted in fast conductors (section~\ref{sec:extval}).

Across the reference pool, $\PsiNSO$ broadly orders the seven structural
families from more open to more compact prototypes
(section~\ref{sec:psi_dist}), and the five named benchmark conductors lie
towards the favourable end of the distribution. This ordering is
necessarily confounded by chemistry, doping and mobile species, which
vary within most families. The dimensionality term $X_3$ does vary across
the pool (section~\ref{sec:psi_dist}), but enters the composite as
$-\ln d_{\mathrm{perc}}$ with negligible weight, so $\PsiNSO$ is effectively
untested with respect to pathway dimensionality. That $d_{\mathrm{perc}}$ is
assigned correctly rests on the $\beta$-alumina benchmark, which returns the
expected $d_{\mathrm{perc}}=2$. $\PsiNSO$ is therefore
best regarded as a theory-motivated screening hypothesis rather than a
validated conductivity estimator.

The original motivation was to provide a low-cost label for conditioning
generative models of crystal structures. Such a label need not predict
conductivity directly, but should be computable across a large training
set, respond to physically meaningful structural variation, and enrich
the generated distribution in candidates worth subsequent dynamical
validation. $\PsiNSO$, or a descriptor constructed from the same
landscape statistics, is computable in seconds and so cheap enough to
label structures at database scale. Among its components, the percolation barrier has the
firmest theoretical basis and the longest history as a bond-valence
screening criterion. Whether the resulting descriptor can steer
generation usefully, and whether any enrichment survives dynamical
validation, remain open questions.

Two improvements follow directly from the present analysis. First, the
roughness contribution should be evaluated from a scale-separated
residual of the landscape, with the Zwanzig average computed directly
rather than through the Gaussian closure. Second, the more fundamental
limitation is the tagged-particle reduction itself. Concerted
migration~\cite{he2017,pu2025}
enters through the distinct part of the current correlation function,
which is retained by the nonequilibrium statistical operator formalism
but cannot be recovered from a single-ion statistic of a static
landscape. A quantitatively validated transport descriptor will therefore
need to recover at least part of this collective contribution.

\section*{Data availability}

Descriptor values for the pool and the code used to compute them are
available at \url{https://github.com/DrewNow/TransportResistance_PsiNSO} and archived at \url{https://doi.org/10.5281/zenodo.25528071}. To respect the ICSD licence, the released table contains
only collection codes, formulae and derived quantities; no
structural data are redistributed. The code reproduces the pool's
construction end to end, from the raw
ICSD extraction to the final pool of section~\ref{sec:pool}.

\section*{Acknowledgements}

It is a pleasure to dedicate this work to Professor Mykhailo
Tokarchuk on the occasion of his seventieth birthday.
The author's introduction to the statistical theory of ionic systems came through the work
carried out under his supervision, and the present paper --- for all that
its methods would have seemed unfamiliar then --- is a direct descendant
of that work.

We thank the UK Engineering and Physical Sciences Research Council
 (EPSRC) for funding through grant number EP/V026887.

\newpage
 \appendix
\renewcommand{\thetable}{A\arabic{table}}
\setcounter{table}{0}
\section{Composition of the validation set}
\label{app:reduction}

\noindent\textbf{Aggregation.} \quad
Where a composition carries more than one room-temperature measurement
($31$ of $417$), the values are aggregated by the median of
$\log_{10}\sigma$; the within-composition spread reaches $7.3$ decades at
worst.

\bigskip
\noindent\textbf{Independence.}\quad
The nearest-composition fallback resolved $46$ of the $94$, against
$48$ by exact reduced formula, and maps several doped compositions onto one
ordered parent; five pairs are a single composition entered twice under
different formula spellings. The largest structural family accounts for
$27\%$ of the set.

\bigskip
\noindent\textbf{Selection bias.}\quad
Of the retained $94$, $29$ are ``fast''
($\log_{10}\sigma \geqslant -4$, with $\sigma$ in S\,cm$^{-1}$) against $160$ of the
$417$ room-temperature compositions, and $105$ of those fast compositions are
among the $253$ dropped for want of a structural match. The $40$ glass and
amorphous compositions removed are slower than the set as a whole
($10$ fast). Both exclusions therefore act systematically; the direction of
the bias is known, its magnitude unquantified.

\begin{table}[h]
	\centering
	\caption{Reduction from the Liverpool Li-ion conductivity
		database~\cite{lidb}
		to the $n=94$ structures analyzed in
		section~\ref{sec:desc_validation}. The $820$ raw records reduce to $465$ in the
		$15$--$35^{\circ}$C window, of which $434$ are measured and $31$ are Arrhenius
		extrapolations to $25^{\circ}$C. Composition counts are of distinct formula
		strings; the database authors report $403$ unique room-temperature
		compositions for the same records, after formula normalization.}
	\label{tab:attrition}
	\small
	\begin{tabular}{@{}lc@{}}
		\toprule
		Step & Compositions \\
		\midrule
		Raw database, all temperatures & 480 \\
		Restricted to $15$--$35^{\circ}$C & 417 \\
		Glass / amorphous excluded & 377 \\
		Resolved to a Materials Project structure & 124 \\
		BVSE scoring completed & 104 \\
		Percolating path below $E_{\mathrm{cut}}$, finite $\PsiNSO$ & 94 \\
		\bottomrule
	\end{tabular}
\end{table}


\newpage
\ukrainianpart

\title{Дескриптори енергетичного ландшафту як проксі-показники переносу в іонних провідниках}
\author{А.~Василенко}
\address{Хімічний факультет, Ліверпульський університет, L69 7ZD, Велика Британія}

\makeukrtitle

\begin{abstract}
	\tolerance=3000
Формалізм нерівноважного статистичного оператора (НСО) описує перенос іонів через ядро пам'яті, недоступного на масштабі структурної бази даних. Ми досліджуємо, чи можна апроксимувати це ядро за допомогою статичних значень енергії, зберігаючи при цьому інформацію про перенос. Зведення формалізму до випадку одного іона у параметричному просторі ``валентний зв'язок -- енергія'' дає можливість отримати безрозмірний опір $\Psi_{\mathrm{NSO}}$, поєднуючи бар'єрний член, введений Крамерсом для переходу через поріг перколяції з шорсткістю згідно з Цванцігом. Обчислюваний за лічені секунди, він може маркувати структури на масштабі бази даних, де мітки переносу інакше недоступні. $\Psi_{\mathrm{NSO}}$, загалом, впорядковує структурні прототипи від відкритих каркасів до щільноупакованих структур, як і очікувалося.
Оцінка за відомими значеннями провідності при кімнатній температурі для 94 впорядкованих сполук літію  не виявляє зв'язку 
(Спірмен $\rho=-0.16$, $p\approx0.12$; ROC AUC $=0.60$), але вибірка занадто мала, щоб виключити помірний зв'язок.
При нехтуванні колективними кореляціями струмів та узгодженою міграцією втрачаються ключові механізми переносу швидких іонів. Таким чином, $\Psi_{\mathrm{NSO}}$ є теоретично мотивованим сигналом скринінгу, а не валідованою оцінкою провідності.
	
	\keywords{іонний перенос, іонні тверді тіла, нерівноважна статистична механіка, перколяція}
\end{abstract}

\lastpage

\end{document}